\documentclass[10pt]{article}

\usepackage[utf8]{inputenc}   
\usepackage[T1]{fontenc}      
\usepackage{amsmath, amssymb} 
\usepackage{textcomp} 
\usepackage{url}              
\usepackage[colorlinks=true,linkcolor=blue,citecolor=blue,urlcolor=blue,breaklinks]{hyperref} 
\usepackage{xcolor}           
\usepackage{natbib}            
\usepackage{graphicx}         
\usepackage{caption}
\usepackage{booktabs} 
\usepackage{subcaption}       
\usepackage{textcomp}         
\usepackage{floatrow}         
\usepackage{booktabs}         
\usepackage{multirow}         
\usepackage{array}            
\usepackage{tabularx}         

\usepackage[a4paper,left=2.54cm,right=2.54cm,top=2.54cm,bottom=2.54cm]{geometry}
\usepackage{multicol}         
\usepackage{paracol}          

\usepackage{fancyhdr}
\fancypagestyle{firstpage}{%
  \fancyhead{} 
}
\fancypagestyle{myheader}{%
  \fancyhf{} 
  \fancyhead[C]{\textit{Dharanesh et al./ BIBECHANA xx (202x) xxx-xxx}}
  \fancyhead[R]{\thepage}

}
\usepackage{titlesec}
\titleformat{\section}{\fontsize{10}{12}\selectfont\bfseries}{\thesection}{1em}{}

\usepackage{lipsum} 

\title{\vspace{-0.05cm}\large\textbf{BIBECHANA} \\Vol. xx, No. x, xxx 202x, xx–xx\\ \vspace{0.2cm}{\color{blue}\hrule height 1pt}\vspace{0.2cm}\small ISSN 2091-0762 (Print), 2382-5340 (Online)\\Journal homepage: \url {http://nepjol.info/index.php/BIBECHANA}\\ Publisher: Dept. of Phys., Mahendra Morang A. M. Campus (Tribhuvan University)Biratnagar \vspace{0.2cm}\\ {\color{blue}\hrule height 1pt}\vspace{1cm} {\fontsize{18}{20}\selectfont{\textbf{ 
\textbf{Temporal Evolution of Photospheric Magnetic Fields and Coronal Emission in NOAA AR 12781}
}\\ \vspace{0.1cm}}}}

\author{\textbf{Dharanesh Palaniappan$^{1}${$*$}, Khagendra Katuwal$^{2}$} \vspace{0.5cm}\\
\textit{$^1$Department of Physics, Madras Christian College, University of Madras, India}\\
\textit{$^2$Department of Astronomy, New Mexico State University, Las Cruces, USA}\\
\vspace{-0.2cm}\\
$^{*}$Corresponding author. Email: \url{dharaneshpalaniappan@gmail.com}}
\date{}

\begin{document}
\maketitle

\begin{abstract}
{\color{blue}\hrule height 0pt}
{\fontsize{10}{12}\selectfont
\noindent
\textit{
We investigate the temporal evolution of photospheric magnetic fields and coronal extreme-ultraviolet (EUV) emission in NOAA AR~12781 from 2020 November 7 to 11 using 32 sets of SDO/HMI magnetograms and SDO/AIA 193~\AA{} observations. We estimated the radial magnetic field from HMI line-of-sight measurements using a pixel-wise viewing-angle correction that assumes the field is predominantly radial. We characterized coronal emission using the mean exposure-normalized AIA intensity within the active-region region of interest (ROI). From the first to the last observation, the mean unsigned radial magnetic-field strength decreased by 23.57\%, while the mean AIA 193~\AA{} intensity increased by 24.88\%. The two time series showed a strong anticorrelation, with Pearson and Spearman coefficients of $r_p=-0.9281$ and $r_s=-0.8842$, respectively. After independently removing a linear temporal trend from each series, the coefficients were $r_p=0.0534$ and $r_s=-0.0370$, indicating little correlation between the detrended fluctuations. This result suggests that the anticorrelation in the original time series is largely attributable to opposing long-term trends. The observations show that the mean photospheric field strength decreased while coronal EUV intensity increased during this interval. The analysis does not establish a direct causal relationship between these changes.}
}
\vspace{0.3cm}

\noindent
\textbf{Keywords:}
Active Region Decay, Photospheric Magnetic Fields,
Coronal 193~\AA{} Emission, Solar Dynamics Observatory,
Atmospheric Imaging Assembly, Helioseismic and Magnetic Imager.
\\
\vspace{0cm}

{\color{blue}\hrule height 0.5pt}\vspace{0.2cm}

\noindent
\textbf{Article Information:}\\
Manuscript received: xxx xx, 202x; Revised: xxx xx, 202x; Accepted: xxx xx, 202x\\
DOI: \url{https://doi.org/10.3126/bibechana.v21i1.xxxx }\\
This work is licensed under the Creative Commons CC BY-NC License: \url{https://creativecommons.org/licenses/by-nc/4.0/}
{\color{blue}\hrule height 0.5pt}\vspace{0.2cm}
\end{abstract}
\vspace{1cm}

\begin{multicols}{2}

\section{Introduction}
\label{sec:intro}
\begin{figure*}[ht!]
	\centering
	\includegraphics[width=\textwidth]{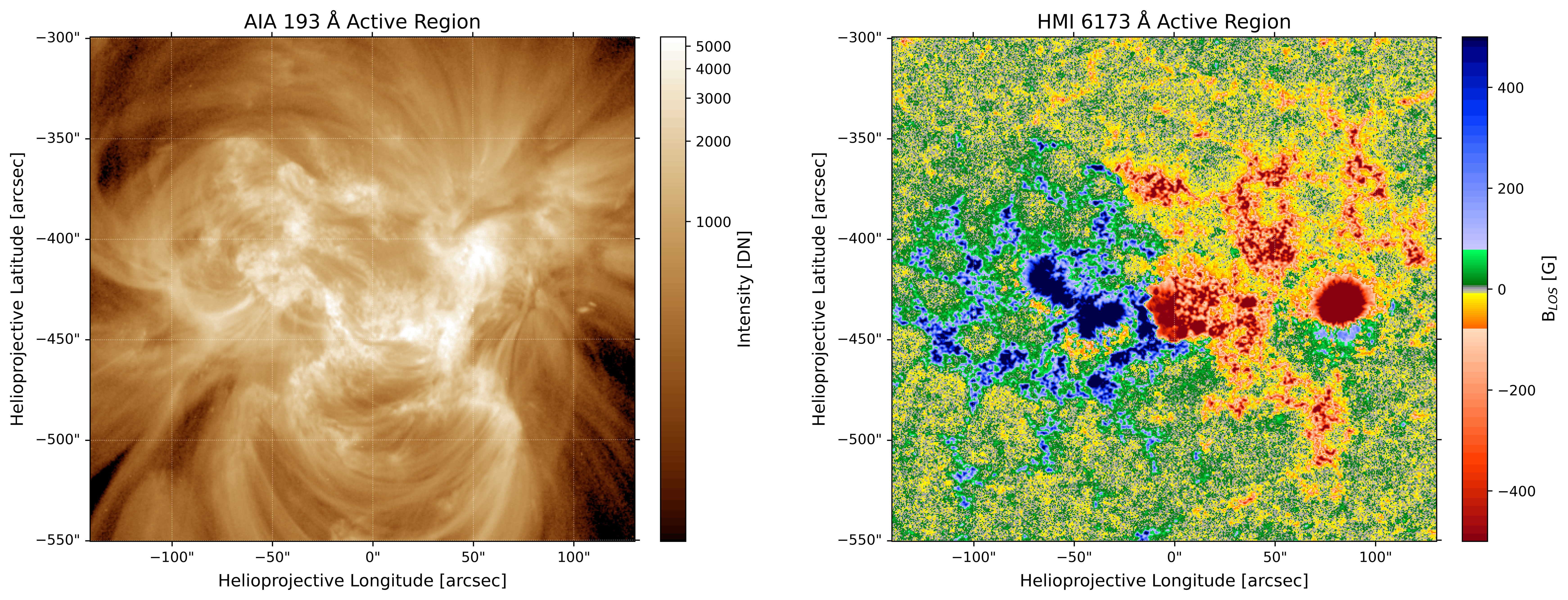}
	\caption{ Co-aligned views of NOAA active region AR 12781 observed by the Solar Dynamics Observatory (SDO). The left panel shows the coronal emission observed by the Atmospheric Imaging Assembly (AIA) at 193~\AA{}, while the right panel displays the corresponding line-of-sight photospheric magnetic field strength measured by the Helioseismic and Magnetic Imager (HMI) at 6173~\AA.}
	\label{fig:cutout}
\end{figure*}
The solar magnetic field plays a fundamental role in governing the structure and dynamics of the solar atmosphere. Magnetic flux generated and transported through the solar interior emerges through the photosphere, forming magnetic structures over a broad range of spatial scales, including active regions (ARs). These regions are characterized by strong concentrations of photospheric magnetic flux, frequently associated with sunspots, and complex magnetic field configurations that extend into the overlying solar atmosphere \citep{BorreroIchimoto2011,2014A&ARv..22...78W,2026arXiv260823665V}. The evolution of these magnetic structures is influenced by flux emergence, photospheric plasma motions, and interactions between magnetic fields of different polarities. Consequently, changes in photospheric magnetic fields can modify coronal magnetic connectivity and influence the energy available for coronal heating and other forms of magnetic activity \citep{2015LRSP...12....1V}.

Solar active regions undergo evolutionary stages that include magnetic flux emergence, development, and eventual decay. During the emergence phase, newly emerging magnetic flux contributes to the growth and development of active-region magnetic structures. As flux emergence decreases, the region may enter a decay phase characterized by fragmentation and dispersal of magnetic concentrations, driven primarily by photospheric convective motions. These processes redistribute magnetic flux over increasingly extended areas and generally reduce the spatially averaged magnetic flux density. In addition, interactions between opposite-polarity magnetic concentrations can result in magnetic flux cancellation, contributing to the disappearance of unsigned photospheric magnetic flux \citep{Martin1985,2015LRSP...12....1V}. However, the dispersal of magnetic concentrations and the disappearance of magnetic flux are distinct physical processes, and a decrease in magnetic-field strength alone does not necessarily indicate flux cancellation.

The relationship between photospheric magnetic fields and coronal emission provides an important observational constraint on the magnetic coupling between different layers of the solar atmosphere. Previous studies have established a positive relationship between total unsigned photospheric magnetic flux and coronal X-ray emission across a broad range of solar and stellar magnetic structures \citep{Pevtsov2003}. Long-term observational investigations of individual active regions have also demonstrated relationships between photospheric magnetic flux density and coronal plasma properties, including temperature, emission measure, and radiative output \citep{2003ApJ...586..579V,2005MNRAS.363..259M}. These findings indicate that coronal emission is closely associated with the underlying magnetic field, although the relationship may vary with an active region's evolutionary state and the thermodynamic conditions of the emitting plasma.

Extreme-ultraviolet (EUV) observations provide a means to investigate coronal plasma evolution and its relationship to photospheric magnetic fields. Active regions frequently exhibit enhanced coronal EUV emission associated with relatively dense plasma confined within magnetic loops. In contrast, coronal holes appear as dark regions in EUV observations because of their relatively low coronal plasma densities and temperature-dependent emission properties, and are characterized by predominantly open magnetic field configurations \citep{2014A&ARv..22...78W,2009LRSP....6....3C,2023AAS...24221404K,2023shin.confE..50K,Katuwal2026}. The Atmospheric Imaging Assembly (AIA) aboard the Solar Dynamics Observatory (SDO) \citep{Pesnell2012} provides multiwavelength observations of the solar atmosphere, while the Helioseismic and Magnetic Imager (HMI) \citep{Schou2012} measures the photospheric magnetic field \citep{2012SoPh..275...17L,2012SoPh..275..229S}. The AIA 193~\AA{} channel is primarily sensitive to emission from Fe~\textsc{xii} under typical coronal conditions, with additional contributions from plasma at other temperatures. The observed EUV intensity depends on the plasma density, temperature distribution, and instrumental temperature response. Consequently, variations in coronal EUV intensity cannot be interpreted solely as changes in photospheric magnetic field strength or in coronal heating. Understanding the relationship between these quantities therefore requires examining their temporal evolution while accounting for observational and geometric effects.

Although previous investigations have established relationships between photospheric magnetic fields and coronal emission, their temporal evolution need not follow identical trends during all stages of active-region development and decay. In particular, an apparent relationship between magnetic-field strength and EUV intensity may reflect their long-term evolution without necessarily indicating a corresponding association between shorter-timescale fluctuations. Distinguishing these contributions is important for interpreting the relationship between photospheric magnetic evolution and coronal plasma emission.

In this study, we investigate the temporal evolution of the decaying active region NOAA AR~12781 over a five-day observational interval using SDO/HMI magnetic-field measurements and SDO/AIA 193~\AA{} observations. We examine changes in the projection-corrected photospheric radial magnetic-field measurements and coronal EUV intensity, including the evolution of the positive and negative magnetic-field components. We further quantify their temporal relationships using Pearson and Spearman correlation analyses and compare the original and detrended time series to distinguish associations arising from long-term evolutionary trends from those present in shorter-timescale variations. Through this analysis, we aim to characterize the relationship between photospheric magnetic-field evolution and coronal EUV emission during the observed decay of NOAA AR~12781.

The remainder of this paper is organized as follows. Section~2 describes the observational data, and Section~3 presents the methodology. Section~4 discusses the results, followed by a summary of the principal findings and conclusions in Section~5.

\subsection{Data}
\label{sec:dataset}

The observational data used in this study were obtained from the SDO. We used extreme-ultraviolet (EUV) images from the AIA at 193~\AA{} to investigate the coronal emission of NOAA AR~12781 \citep{Lemen2012}. The AIA 193~\AA{} channel is primarily sensitive to Fe~\textsc{xii} emission from coronal plasma at temperatures near 1.5~MK \citep{DelZanna2013}. Photospheric magnetic-field observations were obtained from the HMI aboard SDO.

The observational period spans from 2020 November 7 at 00:00~UT to November 11 at 12:00~UT, covering approximately five days of the active region's evolution across the visible solar disk. The AIA full-disk images have a pixel scale of approximately 0.6~arcsec~pixel$^{-1}$. The observations were selected at a nominal cadence of three hours, with 32 sets of AIA and HMI observations available for this study. The observation times are listed in Table~\ref{tab:temporal}. The observational data were retrieved using a Python-based script developed for this study, with the data acquisition code available in \citep{sunpy_community2020,katuwal2025supplementary}

\begin{table*}[htbp]
\centering
\caption{Temporal variations of AIA intensities and corrected HMI magnetic-field parameters for NOAA AR 12781.}
\label{tab:temporal}

\scriptsize
\setlength{\tabcolsep}{4pt}

\begin{tabular}{ccccc}
\toprule
Date (UTC) &
Exposure time (s) &
AIA intensity (DN s$^{-1}$) &
$\overline{B}_{r,\mathrm{unsigned}}$ (G) &
$\overline{B}_{r,\mathrm{signed}}$ (G) \\
\midrule
2020-11-07 00 & 1.999646 & 402.0702109 & 83.62008704 & -2.398977396\\
2020-11-07 03 & 1.999650 & 429.0000233 & 83.14926449 & -2.558182504\\
2020-11-07 06 & 1.999650 & 423.9416375 & 83.73387377 & -3.232983625\\
2020-11-07 09 & 1.999653 & 415.8978952 & 82.70169997 & -3.966629440\\
2020-11-07 12 & 1.999664 & 421.5735786 & 81.36265503 & -4.201047470\\
2020-11-07 15 & 1.999661 & 459.1649810 & 81.50106520 & -3.768453791\\
2020-11-07 18 & 1.999654 & 457.3327837 & 83.23447402 & -3.427438042\\

2020-11-08 00 & 1.999652 & 449.0005127 & 80.76536702 & -4.177472163\\
2020-11-08 03 & 1.999651 & 439.6843793 & 80.74214597 & -3.205132374\\
2020-11-08 06 & 1.999650 & 440.5798881 & 79.96665192 & -4.437265235\\
2020-11-08 09 & 1.999650 & 454.8568916 & 78.89878275 & -4.785054508\\
2020-11-08 12 & 1.999655 & 455.3345786 & 77.60977841 & -4.979469385\\
2020-11-08 15 & 1.999655 & 455.2287382 & 76.92316080 & -5.443938828\\
2020-11-08 18 & 1.999654 & 467.5286697 & 77.25407803 & -5.428173582\\

2020-11-09 00 & 1.999648 & 457.2512413 & 75.02584653 & -5.652284113\\
2020-11-09 03 & 1.999660 & 469.3597435 & 74.32545526 & -5.878508215\\
2020-11-09 06 & 1.999659 & 455.9310246 & 74.50319607 & -6.416176474\\
2020-11-09 09 & 1.999659 & 448.9829537 & 73.89098974 & -6.825098931\\
2020-11-09 12 & 1.999660 & 453.9993736 & 73.03524377 & -6.830161928\\
2020-11-09 15 & 1.999660 & 486.2421869 & 72.15821815 & -6.815953961\\
2020-11-09 18 & 1.999660 & 482.0655123 & 71.03139591 & -8.703823597\\

2020-11-10 00 & 1.999644 & 484.6971650 & 69.18344788 & -8.155244420\\
2020-11-10 03 & 1.999643 & 490.1285228 & 68.97054409 & -7.085260855\\
2020-11-10 06 & 1.999648 & 495.5969040 & 69.87466664 & -5.548312372\\
2020-11-10 09 & 1.999651 & 506.4652341 & 68.82481144 & -5.749238255\\
2020-11-10 12 & 1.999651 & 504.8004836 & 67.78673626 & -5.258385868\\
2020-11-10 15 & 1.999652 & 504.8122484 & 67.17325910 & -5.259223230\\
2020-11-10 18 & 1.999650 & 513.6048033 & 66.41554155 & -5.992850025\\

2020-11-11 00 & 2.000076 & 522.5533394 & 64.21703811 & -5.660997549\\
2020-11-11 03 & 2.000081 & 519.9965920 & 63.76109192 & -5.193026531\\
2020-11-11 09 & 2.000079 & 508.8672572 & 64.73555088 & -2.667149627\\
2020-11-11 12 & 2.000080 & 502.1048158 & 63.91008030 & -2.199764130\\

\bottomrule
\end{tabular}
\end{table*}

\begin{table*}[htbp]
\centering
\caption{Temporal variations of the corrected mean positive and negative radial magnetic-field components in NOAA AR 12781.}
\label{tab:polarity}

\scriptsize
\setlength{\tabcolsep}{8pt}

\begin{tabular}{ccc}
\toprule
Date (UTC) &
$\overline{B}_{r,+}$ (G) &
$\overline{B}_{r,-}$ (G) \\
\midrule
2020-11-07 00 & 87.11975844 & 80.91742856\\
2020-11-07 03 & 86.25492565 & 80.78193692\\
2020-11-07 06 & 86.00479022 & 82.07824420\\
2020-11-07 09 & 84.25670832 & 81.69682610\\
2020-11-07 12 & 82.25645998 & 80.93734509\\
2020-11-07 15 & 83.16086466 & 80.39970660\\
2020-11-07 18 & 85.10709491 & 81.93386256\\

2020-11-08 00 & 81.60952259 & 80.38651141\\
2020-11-08 03 & 81.87466298 & 80.08934764\\
2020-11-08 06 & 80.65471570 & 79.69537383\\
2020-11-08 09 & 78.49822137 & 79.61293967\\
2020-11-08 12 & 76.87944914 & 78.60746397\\
2020-11-08 15 & 75.81213804 & 78.24066853\\
2020-11-08 18 & 76.11069392 & 78.59563997\\

2020-11-09 00 & 74.54200230 & 75.79005290\\
2020-11-09 03 & 73.66645442 & 75.23193664\\
2020-11-09 06 & 73.35826566 & 75.82413045\\
2020-11-09 09 & 71.87865869 & 75.96811688\\
2020-11-09 12 & 71.37715368 & 74.78688025\\
2020-11-09 15 & 70.85061066 & 73.59371466\\
2020-11-09 18 & 68.84081443 & 73.13961903\\

2020-11-10 00 & 67.30447832 & 71.05734482\\
2020-11-10 03 & 67.55158802 & 70.47623232\\
2020-11-10 06 & 69.37340657 & 70.59728698\\
2020-11-10 09 & 68.08399656 & 69.76016470\\
2020-11-10 12 & 67.26426415 & 68.53644877\\
2020-11-10 15 & 66.54387532 & 68.01430121\\
2020-11-10 18 & 65.60680114 & 67.37347462\\

2020-11-11 00 & 62.50412201 & 66.00033752\\
2020-11-11 03 & 62.40223314 & 65.25588550\\
2020-11-11 09 & 64.53667709 & 65.20958898\\
2020-11-11 12 & 63.64960781 & 64.42399811\\

\bottomrule
\end{tabular}
\end{table*}

\section{Methodology}
\label{sec:methodology}

To investigate the relationship between photospheric magnetic-field properties and coronal EUV emission during the decay of NOAA AR~12781, we analyzed the corresponding HMI magnetograms and AIA 193~\AA{} observations. The images were processed using the SunPy Python package, which provides tools for handling solar observations and coordinate transformations. The AIA and HMI observations were spatially aligned using their World Coordinate System (WCS) information and reprojection onto a common coordinate grid.

To isolate the active region from the surrounding quiet-Sun background, we defined a rectangular region of interest (ROI) with an angular size of $270'' \times 250''$. The co-aligned view of AR12781 is given in Figure~\ref{fig:cutout}. The left panel of the figure shows the coronal emission at the 193~\AA {} channel. Whereas the right panel shows the line-of-sight photospheric magnetic field at the 6173~\AA{} channel. The ROI was selected using the AIA 193~\AA{} images and corresponding HMI magnetograms to encompass the main active-region structure. The rectangular ROI maintained a fixed angular size throughout the observation period and was manually repositioned at each of the 32 observation times to follow the apparent motion of the active region across the solar disk. The same ROI was used to extract the corresponding coronal intensity and photospheric magnetic-field measurements.
\begin{figure*}[ht!]
    \centering
    \includegraphics[width=0.8\textwidth]{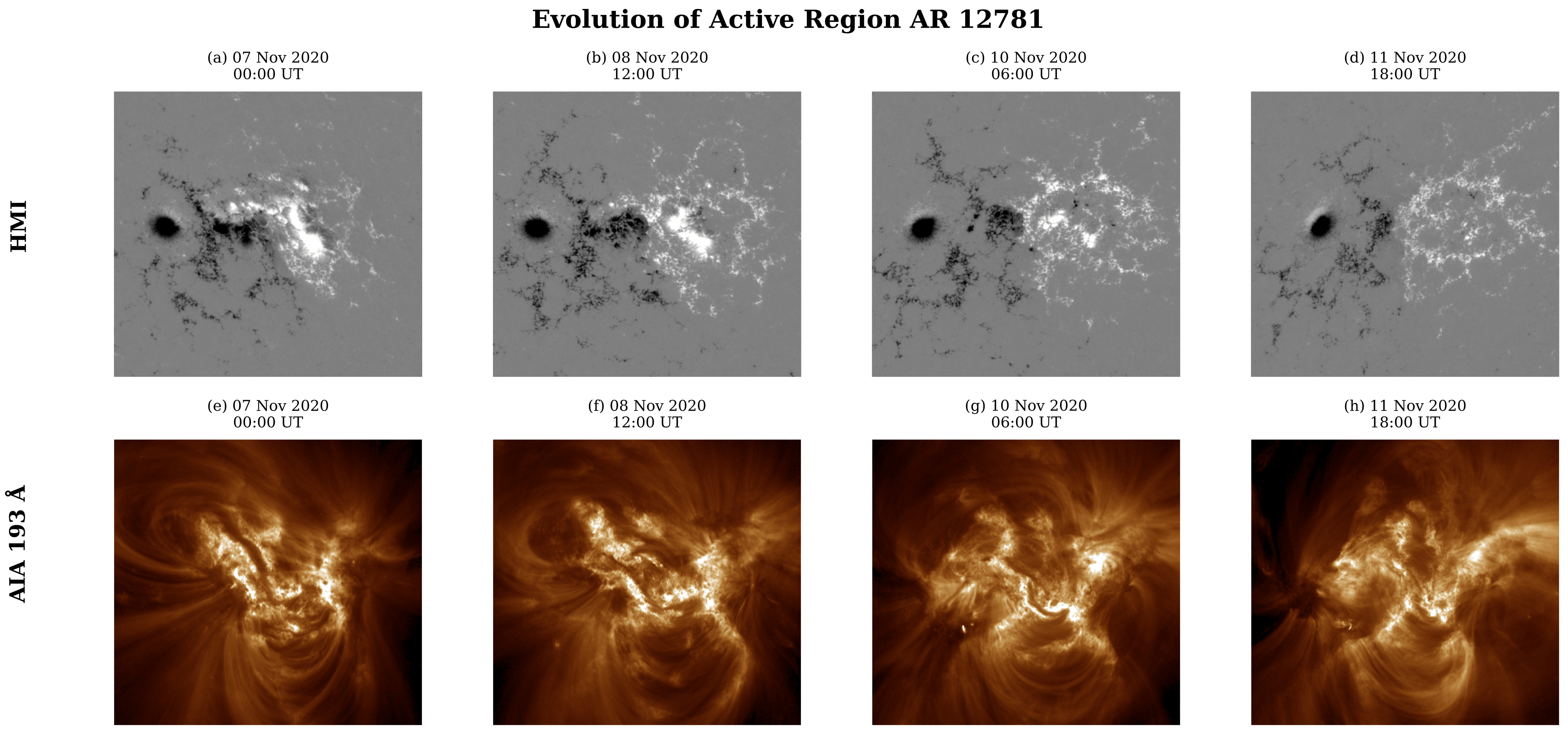}
    \caption{Temporal evolution of NOAA AR~12781 observed by HMI and AIA. The top row (panels a--d) shows HMI magnetograms illustrating the spatial distribution of the photospheric magnetic field, while the bottom row (panels e--h) shows the corresponding coronal structures observed in the AIA 193~\AA{} channel. From left to right, the observations correspond to 2020 November 7 at 00:00~UT, November 8 at 12:00~UT, November 10 at 06:00~UT, and November 11 at 18:00~UT. The images illustrate the evolution of photospheric magnetic concentrations and the associated coronal EUV structures during the active region's decay phase.}
    \label{fig:frame}
\end{figure*}
The HMI line-of-sight (LOS) magnetic-field measurements are affected by the changing viewing geometry as the active region moves across the solar disk. To reduce this projection effect, we estimated the radial magnetic-field component assuming the photospheric magnetic field is predominantly radial. For each pixel, the viewing factor is defined as

\begin{equation}
\mu_i = \cos\theta_i,
\label{eq:mu}
\end{equation}

where $\theta_i$ is the heliocentric angle between the local solar radial direction and the observer's line of sight. The estimated radial magnetic-field component is then given by

\begin{equation}
B_{r,i}
=
\frac{B_{\mathrm{LOS},i}}{\mu_i}
=
\frac{B_{\mathrm{LOS},i}}{\cos\theta_i},
\label{eq:radial}
\end{equation}

where $B_{\mathrm{LOS},i}$ represents the measured LOS magnetic field at the $i$th pixel. This approximation accounts for the geometrical projection of predominantly radial magnetic fields but does not recover nonradial magnetic-field components.

Using the estimated radial magnetic field, we calculated the mean signed and unsigned magnetic-field strengths within the ROI. The mean signed radial magnetic field is defined as

\begin{equation}
\overline{B}_{r,\mathrm{signed}}
=
\frac{1}{N}
\sum_{i=1}^{N} B_{r,i},
\label{eq:signed}
\end{equation}

where $N$ is the total number of valid magnetic-field pixels within the ROI.

The mean unsigned radial magnetic-field strength is calculated as

\begin{equation}
\overline{B}_{r,\mathrm{unsigned}}
=
\frac{1}{N}
\sum_{i=1}^{N}
\left|B_{r,i}\right|.
\label{eq:unsigned}
\end{equation}

To examine the evolution of the two magnetic polarities separately, we calculated the mean positive radial magnetic-field strength as

\begin{equation}
\overline{B}_{r,+}
=
\frac{1}{N_{+}}
\sum_{B_{r,i}>0}
B_{r,i},
\label{eq:positive}
\end{equation}

and the mean magnitude of the negative radial magnetic-field component as

\begin{equation}
\overline{B}_{r,-}
=
\frac{1}{N_{-}}
\sum_{B_{r,i}<0}
\left|B_{r,i}\right|,
\label{eq:negative}
\end{equation}

where $N_{+}$ and $N_{-}$ represent the numbers of valid pixels with positive and negative radial magnetic fields, respectively. All magnetic-field measurements are expressed in gauss (G).

The coronal emission was quantified using the mean AIA 193~\AA{} intensity within the corresponding ROI. To account for differences in exposure duration, the AIA image values were normalized by their respective exposure times. The mean exposure-normalized intensity is defined as

\begin{equation}
\overline{I}_{193}
=
\frac{1}{N_I}
\sum_{i=1}^{N_I}
I_{193,i},
\label{eq:aia_mean}
\end{equation}

where $I_{193,i}$ is the exposure-normalized intensity of the $i$th valid pixel, expressed in DN~s$^{-1}$, and $N_I$ is the total number of valid intensity pixels within the ROI.

To quantify the temporal relationship between photospheric magnetic-field properties and coronal EUV emission, we calculated the Pearson ($r_p$) and Spearman ($r_s$) correlation coefficients between the mean unsigned radial magnetic-field strength and mean AIA 193~\AA{} intensity. Pearson's coefficient measures the strength of a linear relationship, while Spearman's coefficient evaluates the strength of a monotonic relationship between the two variables.

To determine whether the observed correlations were primarily associated with their long-term temporal evolution, we independently fitted a linear least-squares trend to each time series as a function of elapsed observation time. The fitted trends were then subtracted from the corresponding original measurements to obtain detrended residuals. Pearson and Spearman correlation coefficients were subsequently calculated between the residual time series to examine the relationship between the remaining magnetic-field and EUV intensity variations after removal of their linear temporal trends.
\begin{figure*}[ht!]
    \centering
    \includegraphics[width=0.8\textwidth]{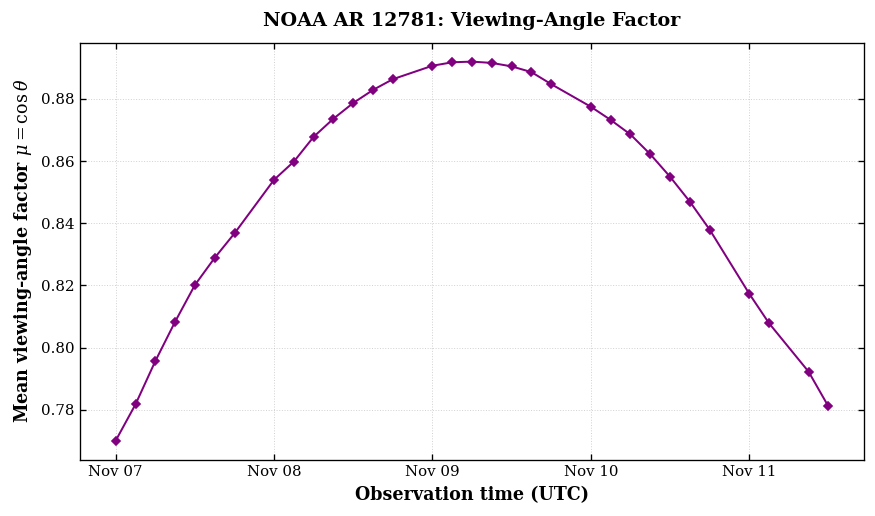}
    \caption{Temporal evolution of the mean viewing-angle factor ($\mu=\cos\theta$) for NOAA AR~12781 from 2020 November 7 to 11, where $\theta$ is the heliocentric angle. The viewing factor increases from approximately 0.77 to a maximum of 0.89 as the active region approaches the disk center, then decreases to approximately 0.78 as it moves away from the disk center. This variation illustrates the changing viewing geometry during the observing period.}
    \label{fig:correction}
\end{figure*}

\section{Results and Analysis}
\subsection{Spatial Evolution of NOAA AR 12781}
Figure~\ref{fig:frame} shows the temporal evolution of NOAA AR~12781 using representative HMI magnetograms and AIA 193~\AA{} observations at four different times. The HMI magnetograms (panels a--d) reveal changes in the spatial distribution of photospheric magnetic fields during the observing period. Strong magnetic concentrations remain visible, although their spatial distribution and structure change as the active region evolves. The corresponding AIA 193~\AA{} images (panels e--h) show bright coronal structures and extended loop systems that also undergo morphological changes. Despite the evolution of the photospheric magnetic-field distribution, prominent coronal EUV emission remains visible throughout the observations. These images provide an overview of the active region's spatial evolution, while the temporal changes in magnetic-field strength and coronal EUV intensity are quantified in the following sections.

\subsection{Viewing Geometry During the Active Region's Disk Passage}
\label{sec:viewing_geometry}

The spatial evolution shown in Figure~\ref{fig:frame} occurred as NOAA AR~12781 moved across the visible solar disk. Since the HMI line-of-sight (LOS) magnetic-field measurements {\citep{2016SoPh..291.1887C}} depend on the viewing geometry, we examined the temporal variation of the viewing-angle factor, $\mu=\cos\theta$, where $\theta$ is the heliocentric angle. As shown in Figure~\ref{fig:correction}, the mean viewing factor increased from approximately 0.77 on November 7 to a maximum of 0.89 around November 9, before decreasing to approximately 0.78 on November 11. This variation indicates that the active region approached the disk center and subsequently moved away from it.

For a predominantly radial magnetic field, the observed LOS component depends on the viewing angle and would increase in magnitude as the region approaches disk center if the underlying radial field remained unchanged. Therefore, changes in viewing geometry must be considered when interpreting the evolution of the photospheric magnetic field. As described in Section~\ref{sec:methodology}, we applied a pixel-wise projection correction to estimate the radial component of the magnetic field \citep{2017SoPh..292...36L}. Having established the variation in viewing geometry, we next examine the temporal evolution of the projection-corrected mean unsigned radial magnetic field strength to determine whether the active region exhibits an overall decrease in photospheric magnetic field magnitude over the observing period.

\begin{figure*}[ht!]
\centering
\includegraphics[width=0.8\textwidth]{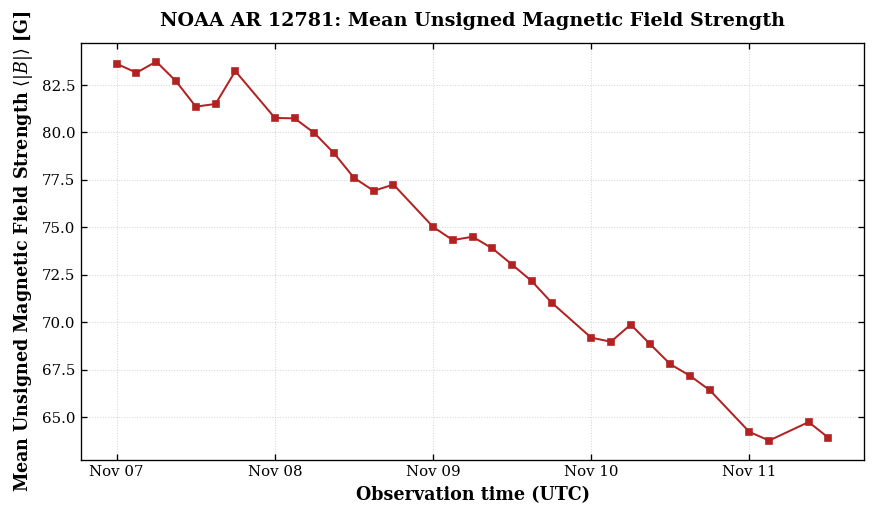}
\caption{Temporal evolution of the mean unsigned radial magnetic-field strength in NOAA AR~12781 from 2020 November 7 to 11. The radial magnetic field was estimated from SDO/HMI line-of-sight magnetograms using a viewing-angle correction, assuming a predominantly radial field. The mean unsigned field exhibits an overall decreasing trend, with short-term fluctuations, reaching a maximum of 83.73~G on November 7 before decreasing to 63.91~G at the final observation.}
\label{fig:unsigned_field}
\end{figure*}

\subsection{Temporal Evolution of the Mean Unsigned Photospheric Magnetic Field}
\label{sec:magnetic_evolution}

We examined the variation in viewing geometry (Figure~\ref{fig:correction}), and then investigated the temporal evolution of the photospheric magnetic field strength in NOAA AR~12781. Figure~\ref{fig:unsigned_field} shows the mean unsigned radial magnetic field strength, estimated from the HMI line-of-sight magnetograms after applying the viewing-angle correction. The magnetic field exhibits an overall decreasing trend during the observing period, with several short-term fluctuations. It reached a maximum of 83.73~G on November 7 at 06:00~UT and subsequently decreased to 63.91~G on November 11 at 12:00~UT, corresponding to a reduction of approximately 23.67\% from the observed maximum. The decrease from the first to the last observation was 23.57\%. This decreasing trend implies the decay of the active regions.

Although temporary increases in magnetic-field strength are observed, particularly during the early part of the observing period and around November 10, the overall trend remains downward. This decrease persists after applying the viewing-angle correction discussed in the previous section, suggesting that the observed weakening cannot be explained solely by changes in viewing geometry. The results are consistent with a gradual weakening of the mean photospheric magnetic-field strength within the selected region of interest during the decay of NOAA AR~12781. This behavior is consistent with the evolution of decaying active regions, in which photospheric magnetic concentrations undergo dispersal and redistribution \citep{2015LRSP...12....1V}. While the unsigned magnetic field provides a measure of the average magnetic-field magnitude, it does not distinguish between positive and negative polarities. To further investigate the magnetic evolution of NOAA AR~12781, we next examine the mean signed radial magnetic field and the contributions from the individual magnetic polarities.

\begin{figure*}[ht!]
    \centering
    \includegraphics[width=0.8\textwidth]{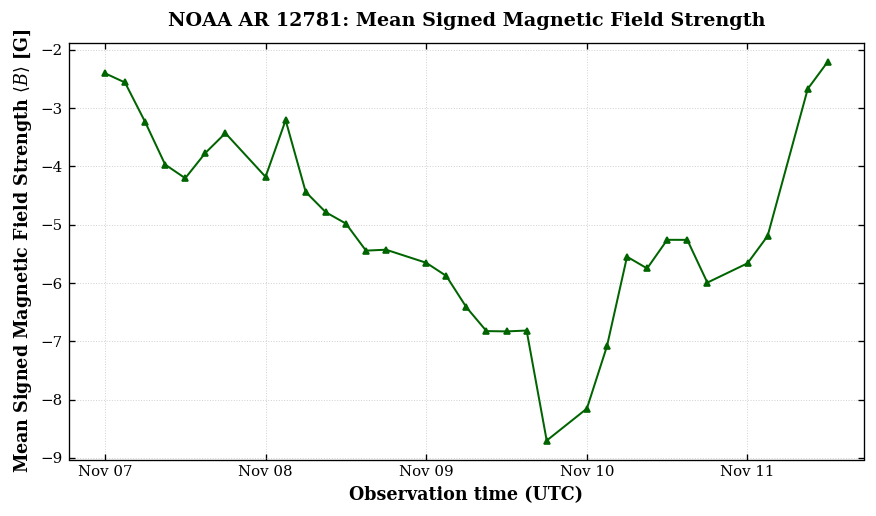}
    \caption{Temporal evolution of the mean signed radial magnetic field in NOAA AR~12781 from 2020 November 7 to 11, estimated from SDO/HMI line-of-sight magnetograms using a viewing-angle correction ($\mu=\cos\theta$). The mean signed field remains negative throughout the observing period, reaching its most negative value of approximately $-8.7$~G around November 9--10 before increasing toward less negative values.}
    \label{fig:signed_field}
\end{figure*}

\subsection{Evolution of the Mean Signed Photospheric Magnetic Field}
\label{sec:signed_field}

The mean unsigned radial magnetic field shown in Figure~\ref{fig:unsigned_field} exhibits an overall decreasing trend, but it does not distinguish between positive and negative magnetic polarities. To examine the evolution of the polarity contributions, we analyzed the mean signed radial magnetic field, as shown in Figure~\ref{fig:signed_field}.

Unlike the unsigned field, the mean signed magnetic field exhibits a non-monotonic evolution and remains negative throughout the observing period. It initially decreases from approximately $-2.4$~G on November 7 to a minimum of approximately $-8.7$~G around November 9--10, before increasing toward $-2.2$~G near the end of the observations. The consistently negative values indicate that the negative polarity contributes more to the signed magnetic-field average within the selected region of interest.

The contrasting evolution of the signed and unsigned magnetic fields suggests that the photospheric magnetic field distribution changes over the observing period. While the mean unsigned field decreases overall, the signed field exhibits substantial variation, indicating shifts in the relative contributions of positive and negative magnetic polarities.

To further investigate the magnetic-field evolution, we next examine the mean strengths of the positive and negative magnetic polarities separately. This allows us to determine whether the overall weakening of the photospheric magnetic field is associated with changes in both polarities.

To further examine the evolution of individual magnetic polarities, we analyzed their mean radial magnetic field strengths separately. As shown in Table~\ref{tab:polarity}, the mean positive magnetic-field strength decreased from 87.12~G to 63.65~G, corresponding to a reduction of 26.94\%. Similarly, the mean magnitude of the negative magnetic field decreased from 80.92~G to 64.42~G, representing a reduction of 20.39\%. These results show that both polarities exhibit an overall weakening during the observing period. However, the signed magnetic field follows a non-monotonic evolution, indicating that changes in the relative contributions of the two polarities are not fully described by their mean strengths alone.

\begin{figure*}[ht!]
	\centering
	\includegraphics[width=\textwidth]{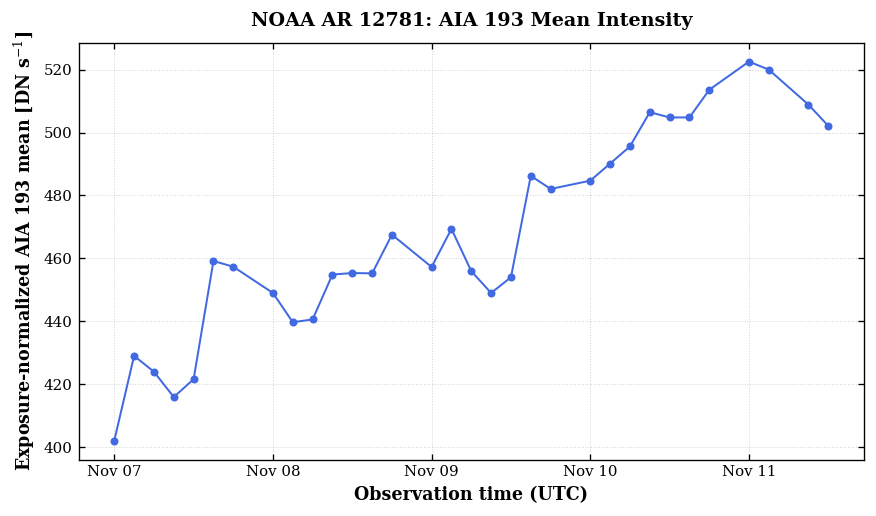}
	\caption{Temporal evolution of the mean exposure-normalized AIA 193~\AA\ intensity of NOAA AR~12781 from 2020 November 7 to 11, obtained from SDO/AIA observations. The mean intensity increases from approximately 402~DN~s$^{-1}$ on November 7 to a maximum of approximately 522~DN~s$^{-1}$ on November 11, then gradually decreases toward the end of the observing period.}
	\label{fig:aia}
\end{figure*}
\subsection{Temporal Evolution of Coronal EUV Emission}
\label{sec:coronal_evolution}

Having examined the evolution of the photospheric magnetic field, we next investigate the corresponding changes in coronal EUV emission using AIA 193~\AA{} observations, as it is sensitive to emission from coronal plasma and is widely used to investigate the thermal structure and evolution of active regions and coronal features \cite{2010A&A...521A..21O}. Figure~\ref{fig:aia} shows the temporal evolution of the mean exposure-normalized AIA 193~\AA{} intensity within the selected region of interest.

In contrast to the overall decrease in the mean unsigned photospheric magnetic field strength, the coronal EUV intensity shows an increasing trend during the observing period. The mean intensity increased from 402.07~DN~s$^{-1}$ on November 7 at 00:00~UT to 502.10~DN~s$^{-1}$ on November 11 at 12:00~UT, corresponding to an increase of approximately 24.88\%. The intensity reached a maximum of 522.55~DN~s$^{-1}$ on November 11 at 00:00~UT, representing an increase of approximately 29.97\% relative to the initial observation. Although several short-term fluctuations are present, the overall trend indicates an increase in coronal EUV emission during the observed evolution of NOAA AR~12781.

This behavior contrasts with the decreasing mean unsigned radial magnetic field strength shown in Figure~\ref{fig:unsigned_field}. The simultaneous magnetic weakening and coronal brightening indicate that these two quantities evolved in opposite directions during the observing period. However, an increase in AIA 193~\AA{} intensity does not necessarily imply increased coronal heating, because the observed emission also depends on plasma density, temperature distribution, and line-of-sight structure.

The contrasting evolution of the photospheric magnetic-field strength and coronal EUV intensity motivates a quantitative examination of their statistical relationship. We therefore investigate the Pearson and Spearman correlations between these quantities, including those after removing long-term linear trends.

\subsection{Correlation Between Photospheric Magnetic Fields and Coronal EUV Emission}
\label{sec:correlations}

The preceding results show that the mean unsigned photospheric magnetic field strength decreases during the observing period, while the mean AIA 193~\AA{} intensity increases. To quantify the relationship between these two quantities, we calculated the Pearson linear correlation coefficient ($r_p$) and the Spearman rank correlation coefficient ($r_s$). The mean unsigned radial magnetic-field strength and the exposure-normalized AIA 193~\AA{} intensity exhibit a strong negative correlation, with $r_p=-0.9281$ and $r_s=-0.8842$. These results indicate that lower mean magnetic-field strengths are generally associated with higher coronal EUV intensities during the observing period.

To further examine their temporal evolution, we calculated the correlations of both quantities with time. The mean unsigned radial magnetic-field strength exhibits strong negative temporal correlations, with $r_p=-0.9921$ and $r_s=-0.9908$, consistent with its overall decreasing trend. In contrast, the AIA 193~\AA{} intensity shows strong positive temporal correlations, with $r_p=0.9340$ and $r_s=0.9014$, reflecting its overall increase during the same period. These results demonstrate that the photospheric magnetic field strength and coronal EUV intensity exhibit opposing long-term trends during the observed decay of NOAA AR~12781.

Because both quantities vary systematically with time, their strong anticorrelation may be primarily associated with these opposing trends\cite{1926JRSS...89....1Y}. To examine whether the relationship persists independently of the long-term evolution, we removed the linear temporal trend from each time series and calculated the correlations between the resulting residuals. After detrending, the Pearson and Spearman correlation coefficients decreased to $r_p=0.0534$ and $r_s=-0.0370$, respectively. These values indicate that the detrended fluctuations exhibit little linear or monotonic correlation.

The substantial reduction in the correlation coefficients after detrending suggests that the strong anticorrelation in the original measurements is largely attributable to opposing long-term temporal trends rather than to correlated short-term fluctuations. Thus, although the photospheric magnetic-field strength decreases while the coronal EUV intensity increases, the present statistical analysis does not establish a direct causal relationship between these quantities or identify the physical processes responsible for their evolution. It is very interesting that similar trends have been found in the CH Evolution \citep{alestudy}

\section{Summary and Conclusions}
\label{sec:conclusion}

\text In this study, we investigated the temporal evolution of the photospheric magnetic field and coronal extreme-ultraviolet (EUV) emission in the decaying active region NOAA AR~12781. Using SDO/HMI magnetograms and SDO/AIA 193~\AA{} observations, we examined changes in photospheric magnetic field strength and coronal EUV intensity from 2020 November 7 to 11. Our results reveal contrasting temporal trends between the photospheric magnetic field and coronal emission during the observed decay of the active region. The main findings are summarized as follows:

\begin{enumerate}

\item The mean unsigned radial magnetic field strength decreased by 23.57\% from the first to the last observation, indicating an overall weakening of the photospheric magnetic field within the selected region of interest. A similar decrease of 21.39\% was observed in the mean unsigned line-of-sight magnetic field. The declining trend persisted after applying the viewing-angle correction, suggesting that changes in observing geometry alone cannot explain the observed magnetic-field evolution.

\item The mean signed radial magnetic field remained negative throughout the observing period but exhibited a non-monotonic evolution, indicating changes in the relative contributions of the two magnetic polarities. The mean positive radial magnetic field strength decreased by 26.94\%, while the mean negative radial magnetic field strength decreased by approximately 20.39\%. These results show that the overall magnetic weakening was accompanied by decreases in the mean field strengths of both polarities.

\item In contrast to the decrease in photospheric magnetic field strength, the mean exposure-normalized AIA 193~\AA{} intensity increased by 24.88\% from the first to the last observation. This contrasting behavior demonstrates that the coronal EUV intensity and the mean unsigned photospheric magnetic field strength evolved in opposite directions during the observed decay of NOAA AR~12781.

\item The mean unsigned radial magnetic-field strength and AIA 193~\AA{} intensity exhibited a strong negative correlation in the original time series, with Pearson and Spearman correlation coefficients of $r_p=-0.9281$ and $r_s=-0.8842$, respectively. However, after removing the linear temporal trends, the corresponding coefficients decreased to $r_p=0.0534$ and $r_s=-0.0370$. These results indicate that the strong anticorrelation in the original measurements is largely attributable to opposing long-term temporal trends rather than to correlated short-term fluctuations

\item The observed decrease in mean photospheric magnetic-field strength is consistent with the decay of NOAA AR~12781, while the simultaneous increase in coronal EUV intensity highlights the different temporal evolution of the photospheric and coronal observables. Although processes such as magnetic flux dispersal, cancellation, and coronal heating may contribute to active-region evolution, the present analysis does not independently establish these mechanisms. Further spatially resolved magnetic-field analysis and multiwavelength coronal observations are needed to investigate the physical processes responsible for the observed evolution

\end{enumerate}

Overall, our findings demonstrate that photospheric magnetic-field weakening can occur alongside an increase in coronal EUV emission during the observed decay of an active region. The strong anticorrelation in the original time series, together with the nearly vanishing correlations after linear detrending, emphasizes the importance of distinguishing long-term temporal evolution from shorter-timescale variations when investigating the relationship between photospheric magnetic fields and coronal emission.

\section{Acknowledgements}
The authors sincerely thank the Solar Dynamics Observatory (SDO) team for providing the AIA and HMI data used in this study. We also acknowledge the developers of the Python packages Astropy, SciPy, and SunPy, which were used in the analysis of the data.

\bibliographystyle{unsrt} 
\bibliography{references.bib}
\end{multicols}

\end{document}